\documentclass[aps,prd,reprint,superscriptaddress,longbibliography,nofootinbib,floatfix]{revtex4-2}

\IfFileExists{newtxtext.sty}{
  \usepackage[T1]{fontenc}
  \usepackage{newtxtext}
  \usepackage{newtxmath}
}{
  \usepackage{mathptmx}
}

\usepackage{amsmath,amssymb}
\usepackage{graphicx}
\usepackage{xcolor}
\definecolor{caveatred}{rgb}{0,0,0}
\definecolor{newblue}{rgb}{0,0,0.55}

\PassOptionsToPackage{hyphens}{url}
\usepackage[colorlinks=true,linkcolor=blue,citecolor=magenta,urlcolor=blue]{hyperref}
\usepackage{orcidlink}

\begin{document}
\raggedbottom
\title{Light deflection by screened scalar hair in quadratic gravity: the second-order treatment}

\author{\texorpdfstring{Yashmitha Kumaran\,\orcidlink{0009-0006-5655-6931}}{Yashmitha Kumaran}}
\email{yashmitha@astro.unam.mx}
\affiliation{Instituto de Astronom\'{i}a, \href{https://ror.org/01tmp8f25}{Universidad Nacional Aut\'{o}noma de M\'{e}xico}, AP 70-264, 04510 Ciudad de M\'exico, Mexico}

\author{\texorpdfstring{Il\'{i}dio Lopes\,\orcidlink{0000-0002-5011-9195}}{Ilidio Lopes}}
\email{ilidio.lopes@tecnico.ulisboa.pt}
\affiliation{\href{https://ror.org/020hp3377}{Centro de Astrof\'{i}sica e Gravita\c{c}\~ao (CENTRA)}, Departamento de F\'{i}sica, Instituto Superior T\'{e}cnico (IST), \href{https://ror.org/01c27hj86}{Universidade de Lisboa (UL)}, Av.~Rovisco Pais~1, 1049-001 Lisboa, Portugal}

\date{\today}

\begin{abstract}
Light deflection can distinguish compact objects of equal mass only if their exterior fields change photon trajectories. In quadratic gravity, the linearised exterior metric gives a second-order Yukawa correction to the deflection angle that is proportional to the scalar charge. We show that the second-order metric removes it, as the conformal invariance of null geodesics requires, and that the truncated procedure returns the same term for a pure conformal rescaling of the Schwarzschild metric, whatever the scalar profile. What survives is the weight of the scalaron cloud: a correction that is negative, quadratic in the charge and screened as $e^{-2b/\lambda}$. We obtain it in two independent ways, from the stress-energy of the cloud and from the second-order exterior in the Einstein frame, and the two agree to ten digits. A single integral connects the exact massless-scalar limit to the screened regime. For an impact parameter of four scalaron ranges and unit charge, the surviving term is about $4\times10^{-4}$ of the term it replaces. Written in terms of the scalaron amplitude at closest approach, $\phi_0$, the screened deflection is $-(3\sqrt{\pi}/8)\,\phi_0^{2}\,(\lambda/b)^{1/2}$. This form requires no convention for the scalar charge, and at $b=4\lambda$ the curvature of the background changes it by no more than $23\%$ up to $GM/\lambda=0.33$. The equivalent form in terms of the charge holds for $GM/\lambda\lesssim0.02$, where readings of the charge agree to about a third; beyond that the scalar charge depends on where and how it is read off, and its readings differ by a factor of about twenty at $GM/\lambda=0.32$. The same cancellation distinguishes propagation effects, which begin at second order, from local redshifts and massive-particle deflection, which respond at first order: in self-consistent neutron stars the surface redshift shifts by one to two per cent when the scalaron range is comparable to the stellar radius. The result supersedes the linear-in-charge correction in our earlier work.
\end{abstract}

\maketitle

\section{Introduction}
\label{sec:intro}

Light bending tests which degrees of freedom of gravity can affect photon trajectories outside a compact object. A test at second order in the mass of the lens requires a metric accurate to that order. In general relativity, the requirement is familiar: the coefficient $15\pi/4$ for a point mass depends on the second-order metric~\cite{EpsteinShapiro1980,FischbachFreeman1980,KeetonPetters2005}. In modified gravity, a stellar exterior is often available only to first order. The Gauss--Bonnet method~\cite{GibbonsWerner2008}, also used for finite-distance lensing~\cite{Ishihara2016} and extended stellar matter distributions~\cite{KumaranLopes2026b}, can still return a finite second-order term when applied to that truncated metric.

Quadratic gravity, $f(R)=R+\alpha R^2$ with $R$ the Ricci scalar and $\alpha>0$ a coupling constant, is the simplest setting in which to ask whether such a term is physical~\cite{Starobinsky1980,Stelle1978,SotiriouFaraoni2010,DeFeliceTsujikawa2010}. The theory is equivalent to general relativity with one additional massive scalar field, the scalaron~\cite{Whitt1984}, and the linearised exterior of a static source is the Schwarzschild metric dressed by a Yukawa term whose range is fixed by the coupling~\cite{Stelle1978,BerryGair2011}. At first order in the mass of the source the answer is known to be negative: the Yukawa terms cancel in the combination of potentials that bends light, so that the deflection is the general-relativistic one~\cite{Lubini2011,StabileStabile2012}, a result that has been traced to the conformal invariance of Maxwell's equations and extended to a wide class of theories~\cite{GiacchiniShapiro2018,BuoninfanteGiacchini2020}. The underlying principle is well established for scalar fields coupled conformally to matter: light follows the Einstein-frame metric, and feels the scalar only through the curvature that its stress-energy produces~\cite{BrunetonEspositoFarese2007}.

The next order is where a distinction between compact objects could first appear, since a black hole carries no scalaron and a star does~\cite{SotiriouFaraoni2012,Sbisa2019}. In a recent article~\cite{KumaranLopes2026} we evaluated the Gauss--Bonnet integral for the linearised exterior at second order and reported a screened correction, linear in the scalar charge and falling as $e^{-b/\lambda}$ with the impact parameter $b$, where $\lambda$ is the range of the scalaron. That term is what the linearised metric returns. It is not a prediction of quadratic gravity, because the second-order pieces of the metric that the linearisation discards contribute at the same order and cancel it. Here we carry out the second-order treatment and supersede the earlier result.

The second-order metric of Vanderveld, Caldwell and Rhodes already contains the cancellation~\cite{VanderveldCaldwellRhodes2011}. We connect that metric explicitly to the surviving deflection integral at fixed asymptotic mass and evaluate its screened behaviour. The calculation establishes four results. First, the term cancels at every order in the mass of the source, and a null test shows that the truncated procedure returns it for any conformal factor whatever. Second, what survives is the deflection by the stress-energy of the scalaron cloud: it is negative, quadratic in the scalar charge and screened twice as fast as the term it replaces, and a single integral connects it to the exact solution of Janis, Newman and Winicour for a massless scalar~\cite{JanisNewmanWinicour1968,Virbhadra1998}. Third, the result is most robust when written in terms of the scalaron amplitude at closest approach; in terms of the charge it holds for $GM/\lambda\lesssim0.02$, which we establish against two independent solvers and self-consistent stellar solutions. Fourth, light and local clocks respond at different orders: the photon sphere shifts at second order, whilst the surface redshift of a neutron star shifts by one to two per cent, which bears on the modelling of pulse profiles.

Section~\ref{sec:metric} recalls the linearised exterior, Section~\ref{sec:truncated} the term it produces, and Section~\ref{sec:cancel} shows why that term cancels. Section~\ref{sec:survive} derives the surviving correction in two independent ways, Section~\ref{sec:validity} sets out its range of validity, and Section~\ref{sec:rule} sorts the observables by the order at which they respond. Section~\ref{sec:consequences} redraws the affected results of our earlier work and recalls the bounds on the scalaron range, and Section~\ref{sec:conclusion} concludes. The stellar-scale ranges used throughout serve to exercise the calculation. Throughout, we use units with $c=1$, keep Newton's constant $G$ explicit, and adopt the signature $(-,+,+,+)$.

\section{The linearised exterior}
\label{sec:metric}

In quadratic gravity the scalaron is the field $\phi\equiv f'(R)-1=2\alpha R$, and its range is fixed by the coupling as $\lambda=\sqrt{6\alpha}$~\cite{Whitt1984,SotiriouFaraoni2010}. Linearising the field equations about flat space for a static, spherically symmetric source of mass $M$ gives the exterior metric~\cite{Stelle1978,BerryGair2011,KumaranLopes2026}. In the isotropic radial coordinate $\rho$, with $A$ and $C$ the temporal and spatial metric functions, it reads
\begin{align}
ds^2 &= -A\,dt^2 + C\left(d\rho^2+\rho^2d\Omega^2\right), \notag\\
A &= 1-2u-\phi , \qquad C = 1+2u-\phi ,
\label{eq:metric}
\end{align}
where $d\Omega^2$ is the metric of the unit sphere, $u\equiv GM/\rho$, and
\begin{equation}
\phi(\rho) = \frac{2Q}{\rho}\,e^{-\rho/\lambda} , \qquad Q \equiv \frac{q\,GM}{3} .
\label{eq:phi}
\end{equation}
The dimensionless scalar charge $q$ equals unity for a pressureless point mass. For a star, the exterior charge depends on its pressure profile and on its radius relative to the scalaron range~\cite{Sbisa2019}. Stellar structure in this theory has been modelled in Refs.~\cite{PanotopoulosLopes2018,LopesPanotopoulos2018}. The charge vanishes for an isolated vacuum black hole with $R=0$~\cite{SotiriouFaraoni2012}. Equation~(\ref{eq:metric}) is accurate to first order in $u$ and in $\phi$, and to that order only.

Because the spatial part of Eq.~(\ref{eq:metric}) is conformally flat, light propagates as in a medium of refractive index $n\equiv\sqrt{C/A}$, and the deflection angle of a ray of impact parameter $b$ is
\begin{equation}
\hat\alpha(b) = 2\int_{\rho_0}^{\infty}\frac{d\rho}{\rho\sqrt{n^2\rho^2/b^2-1}} - \pi ,
\qquad n(\rho_0)\,\rho_0 = b ,
\label{eq:exact}
\end{equation}
with $\rho_0$ the radius of closest approach. The source and observer are taken at infinity. Finite-distance corrections follow from the same optical metric~\cite{Ishihara2016}. Equation~(\ref{eq:exact}) is equivalent to the Gauss--Bonnet integral of the Gaussian curvature of the optical metric, $n^2$ times the flat metric of the equatorial plane, over the domain bounded by the ray~\cite{GibbonsWerner2008}. We use it in this form because it can be evaluated numerically for a given $n$ without any expansion in $GM$. For a weak perturbation $\delta n$ of the index, it reduces to the first-order expression
\begin{equation}
\delta\hat\alpha(b) = -\frac{\partial}{\partial b}\int_{-\infty}^{\infty}\delta n\,d\ell ,
\label{eq:born}
\end{equation}
where $\ell$ measures distance along the undeflected ray and $\rho=\sqrt{b^2+\ell^2}$.

\section{The term the truncated metric produces}
\label{sec:truncated}

Suppose that Eq.~(\ref{eq:metric}) is taken at face value and the index expanded to second order. One finds
\begin{equation}
n^2 = \frac{1+2u-\phi}{1-2u-\phi} = 1+4u+8u^2+4u\phi+\dots ,
\label{eq:n2trunc}
\end{equation}
in which the scalaron is absent at first order, which is the known cancellation~\cite{Lubini2011,StabileStabile2012,GiacchiniShapiro2018}, and present at second order through the cross term $4u\phi$. The term $4u$ returns the general-relativistic deflection, $\hat\alpha_{\rm GR}=4GM/b$. The cross term changes the index by $\delta n=2u\phi$, and Eq.~(\ref{eq:born}) gives
\begin{equation}
\hat\alpha_{\rm T}(b) = -\frac{\partial}{\partial b}\int_{-\infty}^{\infty}\frac{4GM\,Q}{\rho^2}\,e^{-\rho/\lambda}\,d\ell ,
\label{eq:aT}
\end{equation}
the subscript recalling that the term belongs to the truncated metric. For $b\gg\lambda$ the integrand is confined to $|\ell|\lesssim\sqrt{b\lambda}$ about the point of closest approach, and a saddle-point evaluation yields
\begin{equation}
\hat\alpha_{\rm T}(b) \simeq \frac{4\sqrt{2\pi}}{3}\,q\,\frac{G^2M^2}{\sqrt{\lambda}\,b^{3/2}}\,e^{-b/\lambda} ,
\label{eq:aTclosed}
\end{equation}
or, as a fraction of the leading general-relativistic deflection,
\begin{equation}
\delta_{\rm T} \equiv \frac{\hat\alpha_{\rm T}}{\hat\alpha_{\rm GR}} \simeq \frac{\sqrt{2\pi}}{3}\,q\,\frac{GM}{\lambda}\left(\frac{\lambda}{b}\right)^{1/2}e^{-b/\lambda} .
\label{eq:dT}
\end{equation}
For $q=1$ these are Eqs.~(10) and~(12) of Ref.~\cite{KumaranLopes2026}.

Direct quadrature of Eq.~(\ref{eq:aT}) agrees with the saddle-point estimate to $16\%$ at $b=4\lambda$, $6.5\%$ at $b=12\lambda$ and $2\%$ at $b=40\lambda$, the estimate lying below the quadrature in each case. We also integrate Eq.~(\ref{eq:exact}) in the full index of Eq.~(\ref{eq:n2trunc}) and extract its response linear in $q$ from two charge rescalings. This test retains the mass dependence of the truncated index. The ray result differs from the quadrature by about $2\%$ at $GM/\lambda=0.005$, consistent with the shift of closest approach from $b$ to $\rho_0\simeq b-2GM$.

\section{Why the term cancels}
\label{sec:cancel}

The term of Eq.~(\ref{eq:aTclosed}) is of order $G^2M^2$, and at that order the metric of Eq.~(\ref{eq:metric}) is incomplete. What the missing pieces must be follows from the structure of the theory, without solving the second-order field equations.

The physical metric $g_{\mu\nu}$, to which matter and light couple, is related to the Einstein-frame metric $\tilde g_{\mu\nu}$ by~\cite{Whitt1984,SotiriouFaraoni2010,FaraoniNadeau2007}
\begin{equation}
g_{\mu\nu} = \frac{\tilde g_{\mu\nu}}{1+\phi} ,
\label{eq:conformal}
\end{equation}
and in terms of $\tilde g_{\mu\nu}$ the theory is general relativity with a minimally coupled scalar field $\chi\equiv\sqrt{3/(16\pi G)}\,\ln(1+\phi)$,
\begin{align}
\tilde G_{\mu\nu} &= 8\pi G\,\tilde T_{\mu\nu} , \notag\\
\tilde T_{\mu\nu} &= \partial_\mu\chi\,\partial_\nu\chi - \tilde g_{\mu\nu}\left[\tfrac12\tilde g^{\alpha\beta}\partial_\alpha\chi\,\partial_\beta\chi+V(\chi)\right] ,
\label{eq:einstein}
\end{align}
outside the source, where $\tilde G_{\mu\nu}$ is the Einstein tensor of $\tilde g_{\mu\nu}$ and $V$ is the scalaron potential, equal to $\chi^2/(2\lambda^2)$ for weak fields. Two facts now suffice. Null geodesics are invariant under a conformal rescaling of the metric~\cite{Dicke1962,FaraoniNadeau2007,BrunetonEspositoFarese2007}, so that, with $\tilde A$ and $\tilde C$ the functions of the Einstein-frame metric that correspond to $A$ and $C$, the refractive index is
\begin{equation}
n^2 = \frac{C}{A} = \frac{\tilde C}{\tilde A} ,
\label{eq:n2exact}
\end{equation}
from which the conformal factor has dropped out identically. And the source of $\tilde g_{\mu\nu}$ in Eq.~(\ref{eq:einstein}) is quadratic in $\chi$, so that $\tilde A$ and $\tilde C$ are the Schwarzschild functions of the mass $M$ up to corrections of order $\phi^2$. It follows that the index, and with it the path of every light ray, contains no term linear in the scalaron, at any order in $GM$.

The second-order form of the physical metric makes the cancellation explicit. Multiplying the Schwarzschild functions in isotropic coordinates, $\tilde A=1-2u+2u^2$ and $\tilde C=1+2u+\tfrac32u^2$, by $(1+\phi)^{-1}$ gives
\begin{align}
A &= 1-2u-\phi+2u^2+2u\phi+\dots , \notag\\
C &= 1+2u-\phi+\tfrac32u^2-2u\phi+\dots ,
\label{eq:metric2}
\end{align}
and the two cross terms, $+2u\phi$ in $A$ and $-2u\phi$ in $C$, are exactly what Eq.~(\ref{eq:metric}) lacks. They remove $4u\phi$ from Eq.~(\ref{eq:n2trunc}) and leave $n^2=1+4u+\tfrac{15}{2}u^2$, the general-relativistic index. The truncated metric had applied the conformal factor to the flat part of the metric and not to the Newtonian part; the term it produced was the price.

A direct test shows that the term belongs to the truncation and not to the theory. Take any function $\phi(\rho)$ and the metric $g_{\mu\nu}=g^{\rm S}_{\mu\nu}/(1+\phi)$, with $g^{\rm S}_{\mu\nu}$ the isotropic Schwarzschild metric. By Eq.~(\ref{eq:n2exact}) its index is the Schwarzschild one, $\ln n=2u-\tfrac14u^2+O(u^3)$, so that light is deflected exactly as in Schwarzschild whatever $\phi$ is. The truncated procedure replaces $A$ and $C$ by their first-order forms $A_{\rm t}=1-2u-\phi$ and $C_{\rm t}=1+2u-\phi$ and expands:
\begin{equation}
\ln n_{\rm t}=\tfrac12\left(\ln C_{\rm t}-\ln A_{\rm t}\right)=2u+2u\phi+O(3) .
\label{eq:nulltest}
\end{equation}
The term $2u\phi$ is absent from the exact index for every $\phi$. For the Yukawa profile of Eq.~(\ref{eq:phi}) it is the term that gives Eq.~(\ref{eq:aT}), and with it Eq.~(\ref{eq:aTclosed}). The coefficient therefore carries no information about quadratic gravity: the truncation returns it even for a conformal rescaling of Schwarzschild.

The mixed term also cancels when the static second-order metric of Vanderveld, Caldwell and Rhodes is combined in the optical index~\cite{VanderveldCaldwellRhodes2011}. At fixed asymptotic mass, the argument applies to vacuum light rays in theories admitting a regular conformal Einstein frame about a constant-scalar background. It extends to second and higher order the first-order statement of Refs.~\cite{Lubini2011,StabileStabile2012,GiacchiniShapiro2018,BuoninfanteGiacchini2020}, and is the form that the general principle of Ref.~\cite{BrunetonEspositoFarese2007} takes for a screened scalaron.

\section{The term that survives}
\label{sec:survive}

Light is therefore blind to the scalaron as a conformal factor, but not to its weight. In the Einstein frame the scalaron cloud is an ordinary source of gravity, and its stress-energy bends light as any other would. For a static source the deflection of a ray travelling along $\ell$ is governed, in linearised gravity, by the combination $\tilde T_{00}+\tilde T_{\ell\ell}$ of energy density and line-of-sight pressure, the pressure of a source contributing to lensing alongside its energy density~\cite{FaberVisser2006}, which for the scalar field of Eq.~(\ref{eq:einstein}) is
\begin{equation}
\tilde T_{00}+\tilde T_{\ell\ell} = \left(\partial_\ell\chi\right)^2 = \frac{3}{16\pi G}\left(\frac{d\phi}{d\rho}\right)^{2}\frac{\ell^2}{\rho^2} ,
\label{eq:source}
\end{equation}
the potential and the remaining gradient terms cancelling between the two components. The mass $M$ is the total mass measured at infinity, and therefore includes the cloud. A ray of impact parameter $b$ is bent by what lies within the cylinder of radius $b$ about the axis through the lens, so that the part of the cloud outside that cylinder, at cylindrical radius $s>b$, is missing from its deflection:
\begin{equation}
\hat\alpha_{\rm S}(b) = -\frac{4G}{b}\int_{s>b}\left(\tilde T_{00}+\tilde T_{\ell\ell}\right)d^3x .
\label{eq:aS}
\end{equation}
For a spherically symmetric field the integration over angles can be carried out whatever the profile, and Eq.~(\ref{eq:aS}) reduces to a single integral,
\begin{equation}
\hat\alpha_{\rm S}(b) = -\frac{1}{b}\int_{b}^{\infty}\left(\rho^2-b^2\right)^{3/2}\left(\frac{d\phi}{d\rho}\right)^{2}\frac{d\rho}{\rho} ,
\label{eq:aSgeneral}
\end{equation}
valid for weak deflection by a static scalaron profile along an exterior ray. It is the form taken, for a scalar field, by the general expression of Gallo and Moreschi for the deflection by a spherically symmetric distribution of energy and pressure~\cite{GalloMoreschi2011}, which we have evaluated for the scalaron cloud and found to agree with Eq.~(\ref{eq:aSgeneral}) to better than one part in $10^{12}$. For the Yukawa profile of Eq.~(\ref{eq:phi}), write $x=b/\lambda$ and use the integration variable $t=\rho/b$. The deflection becomes
\begin{align}
\hat\alpha_{\rm S}(b) &= -\frac{4Q^2}{b^2}\,\mathcal{S}\!\left(\frac{b}{\lambda}\right) , \notag\\
\mathcal{S}(x) &\equiv \int_{1}^{\infty}\frac{(t^2-1)^{3/2}}{t^5}\,(1+xt)^2\,e^{-2xt}\,dt ,
\label{eq:S}
\end{align}
which retains the full dependence on $b/\lambda$ in this regime.

\begin{figure}[!ht]
\centering
\includegraphics[width=\columnwidth]{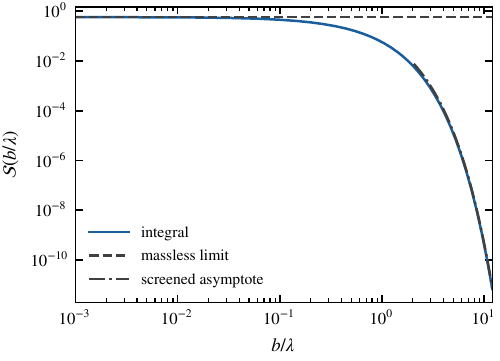}
\caption{The dimensionless lensing deficit across the scalaron range. The solid curve shows the integral in Eq.~(\ref{eq:S}), the dashed line marks its massless limit, and the dash-dotted curve shows its screened asymptote.}
\label{fig:profile}
\end{figure}

Figure~\ref{fig:profile} shows the transition from the massless plateau to exponential screening. For $b\ll\lambda$ the scalaron is effectively massless, $\mathcal{S}\to3\pi/16$, and the correction lowers the second-order coefficient of the deflection from $15\pi/4$ to $15\pi/4-\pi q^2/12$. In this limit the Einstein-frame exterior is the solution of Janis, Newman and Winicour~\cite{JanisNewmanWinicour1968}, the exact static exterior of a massless scalar field in general relativity, whose deflection is known to second order~\cite{Virbhadra1998}. Written in terms of the impact parameter, the second-order term of that work coincides with this coefficient; integrating rays in that solution we recover the coefficient above to better than one part in $10^3$ for scalar charges up to $q=3$. The massless limit is taken at fixed Einstein-frame mass, which agrees with the physical-frame asymptotic mass for every finite scalaron range. For $b\gg\lambda$ the integral is dominated by the neighbourhood of closest approach, $\mathcal{S}\simeq(3\sqrt{\pi}/8)(\lambda/b)^{1/2}e^{-2b/\lambda}$, and we obtain
\begin{equation}
\hat\alpha_{\rm S}(b) \simeq -\frac{\sqrt{\pi}}{6}\,q^2\,\frac{G^2M^2\sqrt{\lambda}}{b^{5/2}}\,e^{-2b/\lambda} ,
\label{eq:aSclosed}
\end{equation}
\begin{equation}
\delta_{\rm S} \equiv \frac{\hat\alpha_{\rm S}}{\hat\alpha_{\rm GR}} \simeq -\frac{\sqrt{\pi}}{24}\,q^2\,\frac{GM}{\lambda}\left(\frac{\lambda}{b}\right)^{3/2}e^{-2b/\lambda} .
\label{eq:dS}
\end{equation}
This is the first correction to the deflection of light that the scalaron produces. It differs from the term of the truncated metric in sign, since a deficit of enclosed mass weakens the bending; in its dependence on the charge, which is quadratic; and in its screening, which is twice as fast because the stress-energy is the square of the field. The scalaron bends light not by what it is but by what it weighs.

The same result takes a form that does not refer to the charge. With $\phi_0$ the scalaron amplitude at the point of closest approach, Eqs.~(\ref{eq:phi}) and~(\ref{eq:aSclosed}) combine into
\begin{equation}
\hat\alpha_{\rm S}(b) \simeq -\frac{3\sqrt{\pi}}{8}\,\phi_0^{\,2}\left(\frac{\lambda}{b}\right)^{1/2} ,
\label{eq:aSlocal}
\end{equation}
which shows that the deflection is set locally, by the field that the ray traverses. Equation~(\ref{eq:aSlocal}) is the form in which the result is most robust, and the one we recommend. Section~\ref{sec:validity} shows that on the curved background it holds to within $23\%$ up to $GM/\lambda=0.33$ at $b=4\lambda$, where the curved-background result at fixed charge exceeds Eq.~(\ref{eq:aSclosed}) by a factor of about $6.6$ ($7.7$ relative to the flat quadrature).

\begin{figure}[!tbp]
\centering
\includegraphics[width=\columnwidth]{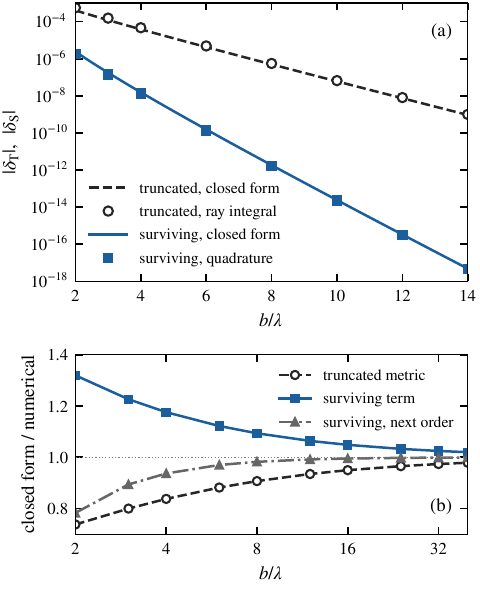}
\caption{(a) Magnitude of the fractional correction to the deflection angle against impact parameter, for $GM/\lambda=0.005$ and $q=1$. Dashed line and open circles: the positive term produced by the truncated metric, from Eq.~(\ref{eq:dT}) and from ray integration of Eq.~(\ref{eq:exact}). Solid line and filled squares: the negative term that survives, from Eq.~(\ref{eq:dS}) and from quadrature of Eq.~(\ref{eq:aS}). (b) Ratio of each approximation to its numerical evaluation in the limit $GM/\lambda\to0$. Open circles and filled squares show the leading approximations. Triangles include the next term in the screened expansion.}
\label{fig:terms}
\end{figure}

\begin{table}[!tbp]
\caption{Fractional corrections to the deflection angle for $GM/\lambda=0.005$ and $q=1$. The truncated-metric term is given by its closed form, Eq.~(\ref{eq:dT}), and by ray integration of Eq.~(\ref{eq:exact}); the surviving term by its closed form, Eq.~(\ref{eq:dS}), by quadrature of Eq.~(\ref{eq:aS}), and by an independent calculation on the curved Schwarzschild background.}
\label{tab:values}
\begin{ruledtabular}
\begin{tabular}{lccc}
 & $b=4\lambda$ & $b=8\lambda$ & $b=12\lambda$ \\
\hline
$\delta_{\rm T}$, closed & $3.83\times10^{-5}$ & $4.95\times10^{-7}$ & $7.41\times10^{-9}$ \\
$\delta_{\rm T}$, rays & $4.65\times10^{-5}$ & $5.54\times10^{-7}$ & $8.03\times10^{-9}$ \\
$\delta_{\rm S}$, closed & $-1.55\times10^{-8}$ & $-1.84\times10^{-12}$ & $-3.35\times10^{-16}$ \\
$\delta_{\rm S}$, quadr. & $-1.32\times10^{-8}$ & $-1.68\times10^{-12}$ & $-3.15\times10^{-16}$ \\
$\delta_{\rm S}$, curved & $-1.35\times10^{-8}$ & $-1.72\times10^{-12}$ & $-3.22\times10^{-16}$ \\
\end{tabular}
\end{ruledtabular}
\end{table}

The two terms are compared in Fig.~\ref{fig:terms} and Table~\ref{tab:values}. Their ratio,
\begin{equation}
\frac{|\delta_{\rm S}|}{\delta_{\rm T}} \simeq \frac{q}{8\sqrt{2}}\,\frac{\lambda}{b}\,e^{-b/\lambda} ,
\label{eq:ratio}
\end{equation}
equals $4\times10^{-4}$ at $b=4\lambda$ for $q=1$ and falls exponentially thereafter. The next term in the large-$x$ expansion of the kernel multiplies the leading screened result by $1-13/(16x)$. In direct quadrature, the absolute relative error falls from $17.6\%$ to $6.3\%$ at $x=4$ and from $9.4\%$ to $1.7\%$ at $x=8$ [Fig.~\ref{fig:terms}(b)].

\subsection{A second derivation from the second-order exterior}
\label{sec:second}

Equation~(\ref{eq:aS}) rests on the linearised source of the cloud and on Gauss's law. As an independent check we solved the Einstein-frame field equations~(\ref{eq:einstein}) for the exterior metric to second order in $GM$, using neither. In isotropic coordinates write $\tilde A=1-2u+2u^2+\bar\alpha$ and $\tilde C=1+2u+\tfrac32u^2+\gamma$, where the polynomial terms are those of Schwarzschild at second order and $\bar\alpha$ and $\gamma$ are the corrections sourced by the cloud, quadratic in the first-order field $\phi_1=2Qe^{-\rho/\lambda}/\rho$. Appendix~\ref{app:einstein} gives the equations and their solutions in terms of exponential integrals. The index follows as
\begin{equation}
\ln n = 2u-\tfrac14u^2+w(\rho) , \qquad w\equiv\tfrac12\left(\gamma-\bar\alpha\right) .
\label{eq:lnn2}
\end{equation}
The pieces of $\gamma$ and of $\tfrac12(\bar\alpha+\gamma)$ that fall as $\rho^{-2}$ cancel identically, so the screened term begins one power of $\rho$ later,
\begin{equation}
w(\rho)\simeq-\frac{3\lambda Q^2}{4}\,\frac{e^{-2\rho/\lambda}}{\rho^3}\left[1-\frac{3\lambda}{2\rho}+\dots\right] .
\label{eq:w}
\end{equation}
Evaluating Eq.~(\ref{eq:born}) for $\delta n=w$ along the straight line gives the function of Eq.~(\ref{eq:S}), $-\partial_b\int w\,d\ell=-(4Q^2/b^2)\,\mathcal{S}(b/\lambda)$, to ten digits at $b/\lambda=2$, $4$ and $8$, and $2w$ solves Eq.~(\ref{eq:optical-laplacian}) of Appendix~\ref{app:jordan} exactly. A saddle point about the point of closest approach then returns Eq.~(\ref{eq:aSclosed}). The two derivations share the field equations and nothing else, so their agreement tests the source of Eq.~(\ref{eq:source}), the deficit argument behind Eq.~(\ref{eq:aS}) and the treatment of the mass. The second-order Schwarzschild coefficient itself, $15\pi/4$, is recovered by integrating exact rays in the isotropic Schwarzschild optical metric ($11.7810$ after Richardson extrapolation in $1/b$, against $15\pi/4=11.7810$).

\section{Range of validity}
\label{sec:validity}

Equation~(\ref{eq:aSclosed}) rests on $b\gg\lambda$ and on a flat background for the scalaron. The second assumption deserves a test, because the exponential makes the result sensitive to where exactly the ray passes, and because for a neutron star the range $\lambda$ need not be large compared with $GM$.

We therefore repeat the calculation on the Schwarzschild background, exactly in $GM$ and to leading order in the cloud. In the Einstein frame we write the exterior as
\begin{equation}
d\tilde s^2 = -N e^{-2\sigma}dt^2 + \frac{dr^2}{N} + r^2d\Omega^2 , \qquad N \equiv 1-\frac{2Gm(r)}{r} ,
\label{eq:metricE}
\end{equation}
with $r$ the areal radius, and $m(r)$ and $\sigma(r)$ the mass and redshift functions. For $\phi\ll1$ the scalaron obeys the linear equation
\begin{equation}
\frac{d^2\phi}{dr^2} + \left(\frac{2}{r}+\frac{1}{N}\frac{dN}{dr}\right)\frac{d\phi}{dr} = \frac{\phi}{\lambda^2N} ,
\label{eq:kg}
\end{equation}
on the background $m=M$, $\sigma=0$, and the Einstein equations~(\ref{eq:einstein}) give its back-reaction as
\begin{align}
G\frac{dm}{dr} &= \frac38\,r^2\left[N\left(\frac{d\phi}{dr}\right)^{2}+\frac{\phi^2}{\lambda^2}\right] , \notag\\
\frac{d\sigma}{dr} &= -\frac34\,r\left(\frac{d\phi}{dr}\right)^{2} ,
\label{eq:backreaction}
\end{align}
with $m\to M$ and $\sigma\to0$ at infinity. The deflection angle in the metric of Eq.~(\ref{eq:metricE}) is
\begin{equation}
\hat\alpha(b) = 2\int_{r_0}^{\infty}\frac{dr}{r\sqrt{N}}\left[\frac{r^2e^{2\sigma}}{b^2N}-1\right]^{-1/2} - \pi ,
\label{eq:exactE}
\end{equation}
with $r_0$ the areal radius of closest approach, and by Eq.~(\ref{eq:n2exact}) it is also the deflection in the physical metric. We solve Eq.~(\ref{eq:kg}) for the decaying solution, integrate Eqs.~(\ref{eq:backreaction}) inwards from infinity, and evaluate the difference between Eq.~(\ref{eq:exactE}) and its Schwarzschild value at the same $b$ and $M$. The calculation shares nothing with Eq.~(\ref{eq:aS}) beyond the field equations. The remaining assumption, that the cloud may be treated to leading order, is tested against a full nonlinear exterior solver in Sec.~\ref{sec:charge}.

\begin{figure}[!tbp]
\centering
\includegraphics[width=\columnwidth]{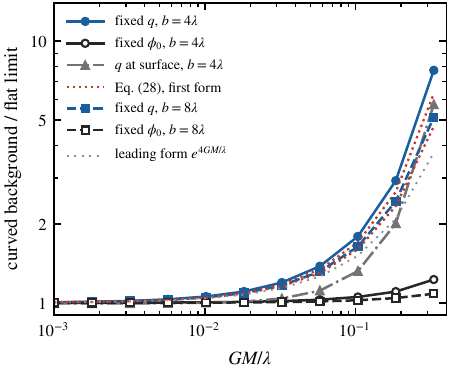}
\caption{Surviving correction computed on the Schwarzschild background, divided by its flat-background limit at the same $b/\lambda$, against $GM/\lambda$, for $b=4\lambda$ (solid lines, circles) and $b=8\lambda$ (dashed lines, squares). Open symbols: at fixed scalaron amplitude $\phi_0$ at closest approach. Filled symbols: at fixed charge $q$, with $\phi_0$ given by Eq.~(\ref{eq:phi}) at the isotropic radius of closest approach. Triangles (dash-dotted line): at fixed charge defined at a surface of isotropic radius $6GM$, for $b=4\lambda$. Red dotted line: the first form of Eq.~(\ref{eq:resum}), $(b/\rho_0)^2e^{2(b-\rho_0)/\lambda}$, with the exact isotropic radius of closest approach, for $b=4\lambda$ (upper) and $b=8\lambda$ (lower). Grey dotted line: its leading form, $e^{4GM/\lambda}$.}
\label{fig:curved}
\end{figure}

Three conclusions follow from Fig.~\ref{fig:curved}. First, the curved-background result approaches the flat-background quadrature as $GM/\lambda\to0$. At fixed amplitude and $GM/\lambda=10^{-3}$ the difference is below one part in $10^3$, which confirms both the source of Eq.~(\ref{eq:source}) and the deficit argument behind Eq.~(\ref{eq:aS}). Second, at fixed amplitude $\phi_0$ the curvature of the background matters little: for $b=4\lambda$ the result stays within $3\%$ of its flat limit up to $GM/\lambda\simeq0.06$ and within $23\%$ at $GM/\lambda=0.33$, with both comparisons taken against the flat-background quadrature. Third, at fixed charge the curvature enhancement relative to flat-background quadrature becomes appreciable. The quadrature is low by $10\%$ at $GM/\lambda\simeq0.02$, by a factor of $1.8$ at $GM/\lambda\simeq0.1$ and by a factor of about eight at $GM/\lambda=0.33$, all for $b=4\lambda$.

The origin of the third effect is geometrical. The ray passes at the isotropic radius $\rho_0\simeq b-2GM$, where the field of Eq.~(\ref{eq:phi}) is larger than at $b$, and the square of the amplitude is enhanced accordingly. To leading order in the amplitude, Eq.~(\ref{eq:aSclosed}) is corrected by
\begin{equation}
\hat\alpha_{\rm S} \to \hat\alpha_{\rm S}\left(\frac{b}{\rho_0}\right)^{2}e^{2(b-\rho_0)/\lambda} \simeq \hat\alpha_{\rm S}\,e^{4GM/\lambda} .
\label{eq:resum}
\end{equation}
Applied to the flat-background quadrature, the first form of this factor reproduces the fixed-charge curves of Fig.~\ref{fig:curved} to about $2\%$ for $GM/\lambda\lesssim0.03$ and to within $20\%$ at $GM/\lambda=0.33$. The second form keeps only the leading term of $b-\rho_0$ and of $b/\rho_0$ in $GM/\lambda$; at $GM/\lambda=0.33$ and $b=4\lambda$ it gives $3.7$, against $6.3$ for the first form and $7.7$ for the curved-background calculation, and it should be read as an order-of-magnitude guide only. A further, milder dependence enters through the definition of the charge itself. On the curved background the scalaron no longer follows Eq.~(\ref{eq:phi}) between two radii $\rho_1<\rho_2$, its amplitude being reduced by a factor of approximately $(\rho_2/\rho_1)^{-GM/\lambda}$, so that a charge fixed at the stellar surface and a charge fixed at the ray differ once $GM/\lambda$ is not small. Figure~\ref{fig:curved} includes the case of a charge fixed at a surface of isotropic radius $6GM$, for which the enhancement at $GM/\lambda=0.33$ and $b=4\lambda$ is $5.7$ in place of $7.7$. The amplitude $\phi_0$ is free of this ambiguity, which is why Eq.~(\ref{eq:aSlocal}) is the form to prefer when $\lambda$ is comparable to $GM$. Sections~\ref{sec:charge} and~\ref{sec:stars} quantify this dependence against full exterior and stellar solutions~\cite{Sbisa2019}.

\subsection{The definition of the charge}
\label{sec:charge}

\begin{figure}[!tbp]
\centering
\includegraphics[width=\columnwidth]{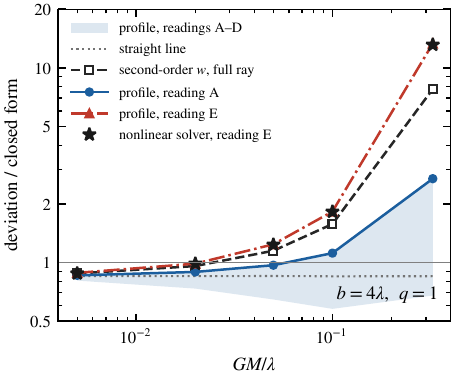}
\caption{Ratio of the deviation to the closed form, Eq.~(\ref{eq:dS}), at $b=4\lambda$ and $q=1$, against $GM/\lambda$. The band spans readings A--D of $Q$ in the profile integration. Reading E and the full nonlinear solver, which use the same convention for $Q$, are shown separately at all five values of $\lambda$, together with the straight-line quadrature and the full ray in the second-order index of Eq.~(\ref{eq:lnn2}). The data are those of Table~\ref{tab:num}.}
\label{fig:regime}
\end{figure}

At $GM/\lambda\gtrsim0.05$ the amplitude $Q$ has to be defined with care. On the curved background the tail is proportional to $r^{-1-GM/\lambda}e^{-r/\lambda}$, so $Q$ depends on the radial coordinate in which it is read off and on a reference scale. We solved the scalar equation $\Box\psi=\lambda^{-2}(1-e^{-\psi})e^{-\psi}$, with $\psi=\ln(1+\phi)$, exactly on the Schwarzschild background, added the $O(\psi^2)$ back-reaction on the metric, and integrated the full null geodesic in the resulting metric. We quote five readings of $Q$: (A) isotropic radius, reference scale $\lambda$; (B) isotropic radius, scale $GM$; (C) areal radius, scale $\lambda$; (D) areal radius, scale $GM$; (E) areal radius, with the flat Yukawa value $\phi=Q\,e^{-r/\lambda}/r$ imposed at $r=32\lambda$, equivalent to a reference scale of $32\lambda$. The fixed-charge cases of Fig.~\ref{fig:curved} are two further readings. Reading E is the one used by a second, independently written code that integrates the full nonlinear Einstein-frame exterior inward from $r=32\lambda$ with the exact scalar potential. Table~\ref{tab:num} and Fig.~\ref{fig:regime} give the results at $b=4\lambda$ and $q=1$.

\begin{table*}[t]
\caption{Fractional deviation from general relativity, relative to $4GM/b$, at $b=4\lambda$ and $q=1$. ``Full ray, 2nd order'' integrates the null geodesic in $n_{\rm Schw}\,e^{w}$ with the flat profile. ``Profile'' is the scalar profile on the Schwarzschild background with back-reaction, in reading A, with the range over readings A--D in brackets, and in reading E. The last column is the full nonlinear exterior solver in reading E.}
\label{tab:num}
\begin{ruledtabular}
\begin{tabular}{rcccccc}
$\lambda/GM$ & closed form & straight line & full ray, 2nd order & profile, A [A--D] & profile, E & nonlinear solver, E\\
\hline
200  & $-1.55\!\times\!10^{-8}$ & $-1.32\!\times\!10^{-8}$ & $-1.36\!\times\!10^{-8}$ & $-1.33\!\times\!10^{-8}$ [$-1.25$, $-1.33$] & $-1.37\!\times\!10^{-8}$ & $-1.36\!\times\!10^{-8}$\\
50   & $-6.19\!\times\!10^{-8}$ & $-5.27\!\times\!10^{-8}$ & $-5.94\!\times\!10^{-8}$ & $-5.54\!\times\!10^{-8}$ [$-4.55$, $-5.54$] & $-6.11\!\times\!10^{-8}$ & $-6.11\!\times\!10^{-8}$\\
20   & $-1.55\!\times\!10^{-7}$ & $-1.32\!\times\!10^{-7}$ & $-1.78\!\times\!10^{-7}$ & $-1.50\!\times\!10^{-7}$ [$-1.00$, $-1.50$] & $-1.92\!\times\!10^{-7}$ & $-1.91\!\times\!10^{-7}$\\
10   & $-3.10\!\times\!10^{-7}$ & $-2.63\!\times\!10^{-7}$ & $-4.88\!\times\!10^{-7}$ & $-3.46\!\times\!10^{-7}$ [$-1.79$, $-3.46$] & $-5.66\!\times\!10^{-7}$ & $-5.64\!\times\!10^{-7}$\\
3.08 & $-1.01\!\times\!10^{-6}$ & $-8.55\!\times\!10^{-7}$ & $-7.82\!\times\!10^{-6}$ & $-2.71\!\times\!10^{-6}$ [$-0.68$, $-2.71$] & $-1.34\!\times\!10^{-5}$ & $-1.32\!\times\!10^{-5}$\\
\end{tabular}
\end{ruledtabular}
\end{table*}

The profile integration in reading E and the independent nonlinear solver agree to $0.1$--$2\%$ at all five values of $\lambda$. For $GM/\lambda\le0.05$ the profile result in reading A lies within $15\%$ of the closed form, and readings A--E differ by $9\%$ at $GM/\lambda=0.005$, $34\%$ at $0.02$ and almost a factor of two at $0.05$. Beyond $GM/\lambda\simeq0.1$ the second-order integration and the profile separate, and the dependence on the definition of $q$ grows quickly. At $GM/\lambda=0.32$ the largest and smallest readings differ by a factor of about $20$, because the tail amplitude carries $r^{-GM/\lambda}$ and a reference radius of $32\lambda$ in place of $\lambda$ changes it by $32^{GM/\lambda}\simeq3.0$. Equation~(\ref{eq:aSclosed}) should therefore be applied for $GM/\lambda\lesssim0.02$ only; Eq.~(\ref{eq:aSlocal}) stays, at $b=4\lambda$, within $3\%$ of its flat-background value for $GM/\lambda\lesssim0.05$ and within $23\%$ at $GM/\lambda=0.33$ (Sec.~\ref{sec:validity}). The fractional deviations in Table~\ref{tab:num} are relative to $4GM/b$; at $b=4\lambda=12.3\,GM$ (the case of Table~\ref{tab:num}) the exact Schwarzschild deflection is $34\%$ larger, which matters whenever a deviation is quoted against the exact value instead.

\subsection{Self-consistent neutron stars}
\label{sec:stars}

In a neutron star $q$ is not an input. The scalar field is fixed by regularity at the centre and decay at infinity. We compared the profile integration with the full nonlinear Einstein-frame star for polytropes $p=K\rho^\Gamma$ and $\epsilon=\rho+p/(\Gamma-1)$, with $\rho$ the rest-mass density and the same $K$ in the central pressure and in the equation of state ($\Gamma=2$, $K=100$ and central density $\rho_c=1.28\times10^{-3}$ in units $G=c=M_\odot=1$) with $\lambda=6$, $12$ and $20$~km, that is $GM/\lambda=0.32$, $0.16$ and $0.095$. In each case the profile integration, which here solves the exact scalar equation with the mass of the cloud included in the background, was normalised only by the star's own scalar field at $r=R+2\lambda$. The deflection deviations $D=\hat\alpha/\hat\alpha_{\rm Schw}(M_{\rm ADM})-1$ at $b=24$, $30$ and $36$~km agree to a relative precision of $4\times10^{-4}$ or better in all nine cases (at most $3.5\times10^{-4}$ in one implementation and $2.3\times10^{-4}$ in the other, both at $\lambda=20$~km and $b=24$~km). Linearising the scalar equation, or leaving the cloud mass out of the background, degrades the agreement to between $5\times10^{-4}$ and $6\times10^{-3}$ at $\lambda=12$ and $20$~km and $b=24$~km. For the star with $\lambda=6~{\rm km}=3.08\,GM$ they are $-1.737\times10^{-6}$, $-1.327\times10^{-7}$ and $-1.151\times10^{-8}$. Read in reading A, that star has $q_{\rm A}\simeq0.95$ (from the tail at $60$--$74$~km; $0.97$ at $40$~km), and the closed form with that charge gives $-6.7\times10^{-7}$ at $b=24$~km in the same normalisation, a factor $2.6$ below the star. The charge read off from $\phi\,r\,e^{r/\lambda}$ falls from $q=1.01$ at $r=18$~km to $0.59$ at $r=70$~km, which is the $r^{-GM/\lambda}$ shift of the tail, so no single value of $q$ describes this star. The agreement is not specific to the equation of state. A stiffer polytrope ($\Gamma=3$, $K=10^{5}$ and central density $\rho_c=1.2\times10^{-3}$ in units $G=c=M_\odot=1$, which give, for $\lambda=6$~km, $M=1.30\,M_\odot$ and a physical radius of $11.6$~km) with $\lambda=6$~km has $D=-1.427\times10^{-6}$, $-1.094\times10^{-7}$ and $-9.52\times10^{-9}$ at the same three impact parameters, and the profile integration reproduces them to a relative precision of $3\times10^{-4}$. We use polytropes because the star enters only as a source of the exterior scalar field, and a polytrope is reproducible without external data. The $\Gamma=2$ model is the standard test star of numerical relativity. The $\Gamma=3$ model is stiffer and more compact ($GM/R_{\rm J}\simeq0.165$ against $0.14$), and the two bracket the effective stiffness of realistic equations of state at these densities. A tabulated equation of state would refine the surface values of Sec.~\ref{sec:rule}, but not the agreement between the two methods, which depends on the exterior alone. The closed form is therefore a guide to the size and sign of the effect for stellar ranges, and its quantitative use requires the profile of the star itself.

\section{Which observables see the scalaron}
\label{sec:rule}

The argument of Section~\ref{sec:cancel} is not specific to the deflection angle. For a static configuration the conformal factor of Eq.~(\ref{eq:conformal}) depends on position alone, so that the null curves of the two metrics coincide as curves in space and the coordinate time that elapses along them is the same. Any observable constructed from null paths between observers far from the source, where $\phi\to0$, is therefore identical in the two frames. It is blind to the scalaron at first order, and responds at second order only, through the weight of the cloud. An observable that involves a clock or a massive particle at a place where $\phi\neq0$ enjoys no such protection.

The time delay follows from the deflection. At fixed positions of source and observer, Fermat's principle~\cite{Blandford:1986zz} gives $d\Delta t/db=-\hat\alpha$, and the contribution of the cloud to the gravitational part of the Fermat delay is
\begin{equation}
\Delta t_{\rm S}(b) = \int_b^\infty\hat\alpha_{\rm S}(b')\,db' \simeq -\frac{\sqrt{\pi}}{12}\,q^2\,\frac{G^2M^2\lambda^{3/2}}{b^{5/2}}\,e^{-2b/\lambda} ,
\label{eq:delay}
\end{equation}
the second form holding for $b\gg\lambda$. The cloud shortens the delay, as it weakens the bending. The integral agrees with the Fermat delay evaluated on the Schwarzschild background to $0.3\%$ at $GM/\lambda=5\times10^{-4}$ and $b=4\lambda$; the asymptotic form converges slowly, exceeding the integral by $50\%$ at $b=4\lambda$ and by $25\%$ at $b=8\lambda$, and the integral is to be preferred.

The photon sphere follows the same rule. In the metric of Eq.~(\ref{eq:metricE}) the critical impact parameter~\cite{Virbhadra:1999nm,Claudel:2000yi,Perlick:2021aok} is the minimum of $r\,e^{\sigma}/\sqrt{N}$, and to leading order in the cloud its shift at fixed total mass, evaluated at $r_{\rm ph}=3GM$, is
\begin{equation}
\frac{\delta b_{\rm c}}{b_{\rm c}}=\sigma(r_{\rm ph})-\frac{M-m(r_{\rm ph})}{M}=-c\!\left(\frac{GM}{\lambda}\right)\phi_{\rm ph}^{2} ,
\label{eq:bc}
\end{equation}
with $\phi_{\rm ph}$ the scalaron amplitude at the photon sphere. The coefficient is positive, so the cloud shrinks the shadow as it weakens the bending. For $GM/\lambda\to0$ it tends to $c=3(\ln3-1)/(2\ln^{2}3)\simeq0.123$, equivalent to $\delta b_{\rm c}/b_{\rm c}=-(\ln3-1)\,q^{2}/6$, which is the expansion of the exact critical impact parameter of the Janis--Newman--Winicour solution~\cite{Virbhadra:2002ju}; our numerical value agrees with it to one part in $10^{5}$. Screening lowers the coefficient at fixed amplitude, to $c=0.093$, $0.074$ and $0.034$ at $GM/\lambda=0.05$, $0.1$ and $0.33$. Equation~(\ref{eq:bc}) applies only to a source compact enough to expose its photon sphere.

The redshift is the simplest unprotected observable. A photon emitted at rest at a point where the scalaron has the value $\phi_{\rm s}$ and received at infinity has
\begin{equation}
1+z = \left(1+\tilde z\right)\left(1+\phi_{\rm s}\right)^{1/2} ,
\label{eq:redshift}
\end{equation}
exactly, where $\tilde z$ is the redshift computed in the Einstein-frame metric. Massive particles are unprotected too. A test particle of speed $v$ follows a timelike geodesic of the physical metric, and at first order its deflection exceeds the general-relativistic value $2GM(1+v^2)/(bv^2)$~\cite{CrisnejoGallo2018} by
\begin{equation}
\Delta\hat\alpha_v = \frac{1-v^2}{v^2}\,\frac{2Q}{\lambda}\,K_1\!\left(\frac{b}{\lambda}\right) ,
\label{eq:massive}
\end{equation}
where $K_1$ is the modified Bessel function of the second kind; the factor $1-v^2$ is the conformal cancellation seen from the other side.

\begin{table}[!tbp]
\caption{Order in the scalaron amplitude at which the leading effect on each observable arises. The first four entries use null paths with asymptotically distant observers. The photon-sphere entry assumes an accessible exterior null orbit. The last two involve a local clock or a massive probe.}
\label{tab:rule}
\begin{ruledtabular}
\begin{tabular}{lcc}
Observable & Order & Leading term \\
\hline
Deflection of light & second & Eq.~(\ref{eq:S}) \\
Time delay & second & Eq.~(\ref{eq:delay}) \\
Image magnification & second & from Eq.~(\ref{eq:S}) \\
Photon sphere and shadow & second & Eq.~(\ref{eq:bc}) \\
Redshift from the surface & first & Eq.~(\ref{eq:redshift}) \\
Deflection of a massive particle & first & Eq.~(\ref{eq:massive}) \\
\end{tabular}
\end{ruledtabular}
\end{table}

Table~\ref{tab:rule} summarises the selection rule. The X-ray pulse profile of a rotating neutron star draws on both classes. At fixed emitting geometry in the static exterior, the link between emission angle and trajectory is conformally invariant, and the exterior paths agree with those of Schwarzschild at first order. At fixed physical circumferential radius, however, the emission surface can shift at first order, which affects pulse visibility~\cite{Sotani2017}. At this order the scalaron enters through the factor $(1+\phi_{\rm s})^{1/2}$ of Eq.~(\ref{eq:redshift}), which multiplies $1+z$, and through the structure of the star. Tracing rays in the linearised metric of Eq.~(\ref{eq:metric}) would attribute to the bending a first-order change that does not exist.

\begin{figure}[!tbp]
\centering
\includegraphics[width=\columnwidth]{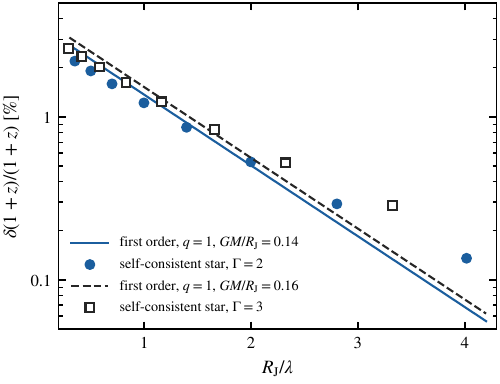}
\caption{Shift of the surface redshift at fixed $GM/R_{\rm J}$ against the physical stellar radius in units of the scalaron range. Symbols: self-consistent neutron stars, for the $\Gamma=2$ polytrope of Sec.~\ref{sec:stars} (filled circles) and a stiffer $\Gamma=3$ polytrope (open squares), with $\lambda$ between $3.5$ and $40$~km. Lines: the first-order estimate for $q=1$, with $\phi_{\rm s}=(2/3)\,u_R\,e^{-R_{\rm J}/\lambda}$, at the mean compactness of each sequence.}
\label{fig:z}
\end{figure}

The redshift can be written exactly in terms of the physical radius. For a static source with $F\to1$ at infinity, $(1+z)^2=A(\infty)/A(R_{\rm s})=F_{\rm s}/\tilde A(R_{\rm s})$, where $F_{\rm s}=1+\phi_{\rm s}$ and $\tilde A=1-2GM/R_{\rm E}$ outside the star, with $R_{\rm E}=\sqrt{F_{\rm s}}\,R_{\rm J}$ the Einstein-frame areal radius and $R_{\rm J}$ the physical one. With $u_R=GM/R_{\rm J}$, to first order in $\phi_{\rm s}$,
\begin{equation}
(1+z)^{-2}\simeq1-2u_R-\left(1-3u_R\right)\phi_{\rm s} .
\label{eq:zexact}
\end{equation}
The relation $R_\infty=R_{\rm J}(1+z)$ holds exactly as in general relativity, but $z$ is no longer fixed by $GM/R_{\rm J}$ alone. Equation~(\ref{eq:redshift}) holds the Einstein-frame redshift fixed, and Eq.~(\ref{eq:zexact}) holds $GM/R_{\rm J}$ fixed, so the fractional changes in $1+z$ are $\phi_{\rm s}/2$ and $\tfrac12(1-3u_R)\phi_{\rm s}/(1-2u_R)$ respectively. Figure~\ref{fig:z} shows the shift at fixed $GM/R_{\rm J}$ for the self-consistent stars of Sec.~\ref{sec:stars}, computed without approximation from the stellar solutions for ranges between $3.5$ and $40$~km. For the $\Gamma=2$ polytrope it is $2.2\%$ at $\lambda=40$~km, $1.6\%$ at $\lambda=20$~km and $0.14\%$ at $\lambda=3.5$~km; for the more compact $\Gamma=3$ polytrope the corresponding values are $2.6\%$, $2.0\%$ and $0.28\%$. Equation~(\ref{eq:zexact}), evaluated with the surface field of each star, reproduces these shifts to better than $1\%$. The first-order exterior with $q=1$, $\phi_{\rm s}=(2/3)\,u_R\,e^{-R_{\rm J}/\lambda}$, estimates the surface field to within about $20\%$ for $\lambda\ge5$~km and is low by a factor of two at $\lambda=3.5$~km, where the star is four scalaron ranges across and the interior matters most. Pulse-profile analyses probe the Einstein-frame geometry through the null rays, so the effect would have to be separated from the equation of state by an independent determination of $R_{\rm J}$, for instance through the mass--radius relation computed for this theory.

Two remarks on scope complete the rule. The single integral of Eq.~(\ref{eq:aSgeneral}) holds for any scalar field coupled conformally to matter, wherever its exterior is in the linear, Yukawa regime; for a coupling of effective strength $\beta_{\rm eff}$, reduced by whatever screening the source enjoys~\cite{KhouryWeltman2004,BachsEstebanLopesRubio2025}, the charge is $q=\sqrt{6}\,\beta_{\rm eff}$ and
\begin{equation}
\hat\alpha_{\rm S}(b) = -\frac{8}{3}\,\beta_{\rm eff}^{\,2}\left(\frac{GM}{b}\right)^{2}\mathcal{S}\!\left(\frac{b}{\lambda}\right) ,
\label{eq:beta}
\end{equation}
quadratic gravity being the case $\beta_{\rm eff}=q/\sqrt{6}$ with $q=1$ for a point mass. Where the exterior of a screened source is nonlinear, as in the thin-shell regime of chameleon models~\cite{KhouryWeltman2004}, Eq.~(\ref{eq:aSgeneral}) still applies once the profile $\phi(\rho)$ is supplied numerically. And the rule is a statement about conformal couplings only: a massive spin-2 mode, such as the one that a Weyl-squared term adds to the action~\cite{Stelle1978}, is not a conformal factor and does bend light at first order~\cite{StabileStabile2012,BuoninfanteGiacchini2020}.

\section{Consequences}
\label{sec:consequences}

\begin{figure}[!tbp]
\centering
\includegraphics[width=\columnwidth]{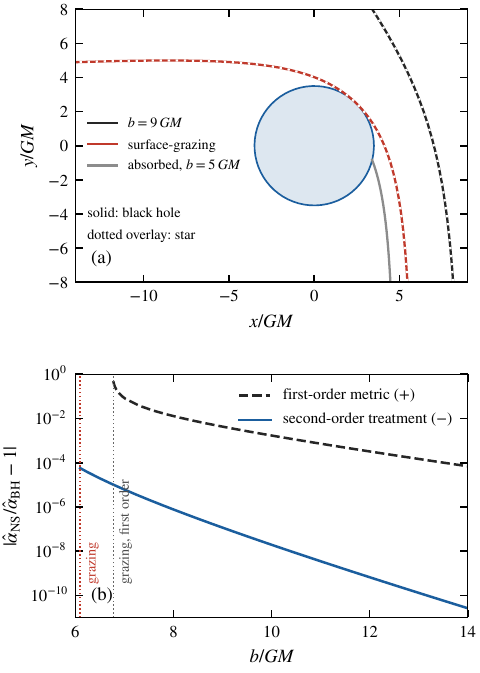}
\caption{Null rays and light deflection in the second-order treatment for a neutron star with $\lambda=1.5\,GM$, $q=2/3$ fixed at the stellar surface, and a surface at isotropic radius $3.5\,GM$ (shaded disc). (a) Null rays in the isotropic coordinate for a black hole (solid lines) and for the star of the same total mass (dotted overlay): the ray at $b=9\,GM$, the surface-grazing ray at $b=6.10\,GM$ and an absorbed ray at $b=5\,GM$. (b) Magnitude of the fractional difference between the deflection by the star and by the black hole against impact parameter. Dashed line: rays traced in the first-order metric of Eq.~(\ref{eq:metric}), for which the difference is positive; it is traced down to $b=6.77\,GM$, where the stellar surface is grazed in that metric. The configuration is the one stated in the caption of the original panel; that panel was computed with $g_{tt}$ alone and the orbit equation in the areal radius, which places its grazing ray at $5.43\,GM$. Solid line: the second-order treatment, for which it is negative. The vertical dotted lines mark the grazing ray in the two treatments. This figure updates the results of Ref.~\cite{KumaranLopes2026}.}
\label{fig:rays}
\end{figure}

The scalar-dependent terms in Eqs.~(10)--(12) of Ref.~\cite{KumaranLopes2026} are superseded by Eqs.~(\ref{eq:aSclosed}) and~(\ref{eq:dS}) here. The new correction is smaller by three to four orders of magnitude at $b=4\lambda$ for unit charge, and supersedes the deflection corrections plotted in Figs.~2 and~3 of that work and the quoted agreement with quadrature. The stellar rays in Fig.~4(b) of that work were traced from the first-order temporal metric function alone, so their scalar-dependent bending shares the same limitation. Figure~\ref{fig:rays} redraws that panel in the second-order treatment, for the parameters used there: $\lambda=1.5\,GM$, $q=2/3$ and a stellar surface at isotropic radius $3.5\,GM$. With $GM/\lambda=0.67$ this configuration lies far outside the range of the closed form, so the cloud is obtained from the nonlinear exterior of Sec.~\ref{sec:charge} on the curved background, with the charge fixed at the stellar surface, where $\phi_{\rm s}=0.012$. The rays of the star and of a black hole of the same mass then coincide to well within the width of the lines. For the ray at $b=9\,GM$ the first-order metric of Eq.~(\ref{eq:metric}) gives a deflection $0.43\%$ larger than its $q=0$ counterpart, whereas the second-order treatment gives a deflection smaller by $1.2\times10^{-7}$. For the ray that grazes the surface, which is the largest effect an exterior ray can show, the deficit is $5.7\times10^{-5}$. In so compact a configuration the numbers depend on the convention for the charge (Sec.~\ref{sec:charge}), and the figure fixes the sign and the order of magnitude only.

The general-relativistic terms in the earlier Eq.~(11), its Eqs.~(4)--(9), the isotropic gauge, the effective $\gamma_{\rm PPN}(r)$, the leading $4GM/b$ deflection and the distinction between a black hole ($q=0$) and a neutron star ($q>0$) are not affected.

The weak-lensing estimates in Sec.~V.D of version~1 of our scalar-charge preprint~\cite{KumaranLopesScalarCharge2026} also use the linear-in-charge term, in its Eq.~(24). Its statements that a vacuum black hole has $q=0$, that the leading deflection is $4M/b$, and that no self-consistent disc yields an observable lensing correction are not affected. The ratios of $4.3$ and $5.1$ between a black hole with a disc at $r_d=3\lambda$ and a neutron star of the same mass are ratios of $q$, and become about $18$ and $26$ for the correction derived here, which is quadratic in $q$. The spherical result derived here leaves the disc deflection to a separate calculation.

An isolated vacuum black hole lenses as in general relativity. A star carrying a scalaron cloud gives a smaller weak deflection at equal total mass, by a fraction that scales as $q^2$. The separation is sharp in principle, but weak lensing at $b\gg\lambda$ does not achieve it in practice; the photon sphere, the surface redshift and the stellar interior remain the channels in which the two objects can be told apart. For pure quadratic gravity with standard matter coupling, laboratory inverse-square-law tests constrain the scalaron range~\cite{BerryGair2011,LeeEtAl2020}. Gravitational-wave observations of binary neutron stars independently bound the range to a few kilometres~\cite{GuptaSagunski2026}. The stellar-scale ranges used here serve to exercise the exterior calculation.

The Double Pulsar PSR J0737$-$3039A/B offers an observational test. At superior conjunction, the pulses from A pass within roughly $10^4$ km of B, a neutron star of mass $1.25\,M_\odot$. The Shapiro delay is about $130\,\mu\mathrm{s}$, and the deflection-induced timing term has been tested to about $15\%$~\cite{HuEtAl2022,FreireWex2024}. For $q=1$ and the illustrative range $\lambda=2500$ km, Eq.~(\ref{eq:S}) gives $|\delta_{\rm S}|\simeq1.9\times10^{-9}$, and Eq.~(\ref{eq:delay}) gives a Fermat-delay shortening of about $5$ fs in the static exterior approximation. Even in the effectively massless limit at that charge, $|\delta_{\rm S}|\simeq1.2\times10^{-5}$. The permitted laboratory-scale range suppresses the effect exponentially at the conjunction distance.

The same consistency test applies to optical calculations in theories with a conformal scalar coupling. A Yukawa-dressed first-order metric reproduces the leading deflection. At second order the conformal factor must multiply the full metric, including the Newtonian potential, to obtain the cancellation.

\section{Conclusions}
\label{sec:conclusion}

We asked whether the scalar hair of a star in quadratic gravity bends light differently from a black hole of the same mass, and at which order. Four results answer the question.

First, the second-order term linear in the scalar charge cancels when the full metric is used. Conformal invariance supplies the cancellation, the explicit mixed metric terms show where the linearised calculation lost it, and the null test shows that the truncated procedure returns the same term for any conformal factor.

Second, the scalaron's stress-energy gives a negative correction to bending at fixed total mass. The exterior weak-deflection integral of Eq.~(\ref{eq:S}) connects the Janis--Newman--Winicour limit to the $q^2e^{-2b/\lambda}$ screened behaviour, and a second derivation from the second-order Einstein-frame exterior gives the same function. At $b=4\lambda$ and $q=1$, its asymptotic magnitude is about $4\times10^{-4}$ of the term of the truncated metric.

Third, the closed form in terms of the charge holds for $GM/\lambda\lesssim0.02$. Beyond that range the scalar charge depends on where and how it is defined, and the amplitude of the scalaron at closest approach, Eq.~(\ref{eq:aSlocal}), is the quantity to use: at $b=4\lambda$, it stays within $3\%$ of its flat-background value for $GM/\lambda\lesssim0.05$ and within $23\%$ at $GM/\lambda=0.33$; two independently coded solvers and self-consistent neutron-star solutions support the calculation throughout.

Fourth, the conformal cancellation separates null propagation from observables that involve local clocks or massive probes. In the static exterior, the former first responds to the scalaron's stress-energy, whilst the latter can respond linearly to the field. The surface redshift is the clearest case, with shifts of one to two per cent in self-consistent stars when the range is comparable to the stellar radius, and it is degenerate with the equation of state unless the physical radius is known independently.

The principal limitation is one of input: the calculation treats the scalaron cloud to leading order and, outside the self-consistent stars of Sec.~\ref{sec:stars}, takes its exterior charge as given. The result applies to any static spherical exterior and provides the starting point for slowly rotating sources, for which the first-order bending in quadratic theories is known~\cite{BuoninfanteGiacchini2020}. Within this regime, the leading optical signature of scalar hair is the deflection deficit produced by the cloud at fixed total mass.

\begin{acknowledgments}
Y.K. acknowledges support from the Postdoctoral Fellowship Program (POSDOC) of the Universidad Nacional Aut\'onoma de M\'exico. I.L. thanks the Funda\c{c}\~ao para a Ci\^encia e Tecnologia (FCT), Portugal, for the financial support to the Centre for Astrophysics and Gravitation (CENTRA/IST/ULisboa) through grant No.~UID/PRR/00099/2025 (\url{https://doi.org/10.54499/UID/PRR/00099/2025}) and grant No.~UID/00099/2025 (\url{https://doi.org/10.54499/UID/00099/2025}).
\end{acknowledgments}

\section*{Data availability}

The numerical results presented in this article, and the code used to obtain them, are available from the authors upon reasonable request.

\appendix

\section{Saddle-point evaluations}
\label{app:saddle}

For $b\gg\lambda$ the exponentials in Eqs.~(\ref{eq:aT}) and~(\ref{eq:aS}) confine the integrands to the neighbourhood of closest approach, where $\rho\simeq b+\ell^2/(2b)$. In Eq.~(\ref{eq:aT}) this gives
\begin{equation}
\int_{-\infty}^{\infty}\frac{e^{-\rho/\lambda}}{\rho^2}\,d\ell \simeq \frac{e^{-b/\lambda}}{b^2}\sqrt{2\pi b\lambda} ,
\end{equation}
and the derivative with respect to $b$ acts, to leading order in $\lambda/b$, on the exponential alone, which yields Eq.~(\ref{eq:aTclosed}). In Eq.~(\ref{eq:aS}) we use spherical coordinates about the lens, with $\theta$ the angle from the direction of the ray. On the sphere of radius $\rho>b$ the region $s>b$ is $|\cos\theta|<(1-b^2/\rho^2)^{1/2}$, over which the factor $\ell^2/\rho^2=\cos^2\theta$ of Eq.~(\ref{eq:source}) integrates to $(4\pi/3)(1-b^2/\rho^2)^{3/2}$; Eq.~(\ref{eq:aSgeneral}) follows. For $b\gg\lambda$ we set $\rho^2-b^2\simeq2b(\rho-b)$ and $(d\phi/d\rho)^2\simeq4Q^2e^{-2\rho/\lambda}/(\lambda^2b^2)$, and the remaining integral, $\int_0^\infty y^{3/2}e^{-2y/\lambda}dy=(3\sqrt{\pi}/4)(\lambda/2)^{5/2}$, gives Eq.~(\ref{eq:aSclosed}). In both cases the leading correction is of relative order $\lambda/b$, with opposite signs, in agreement with Fig.~\ref{fig:terms}(b).

To obtain the next screened term directly from Eq.~(\ref{eq:S}), set $y=x(t-1)$. For $x\gg1$,
\begin{align}
\mathcal S(x)
&= \frac{2^{3/2}e^{-2x}}{\sqrt{x}}
\int_0^\infty y^{3/2}e^{-2y} \notag\\
&\quad\times\left[1+\frac{2-9y/4}{x}+O(x^{-2})\right]dy \notag\\
&= \frac{3\sqrt{\pi}}{8}\frac{e^{-2x}}{\sqrt{x}}
\left[1-\frac{13}{16x}+O(x^{-2})\right].
\label{eq:Snext}
\end{align}
The first correction follows from the weighted mean $\langle y\rangle=5/4$. The expansion applies to the flat-background kernel.

For $b\ll\lambda$ the profile is $\phi=2Q/\rho$ and Eq.~(\ref{eq:aSgeneral}) gives $\hat\alpha_{\rm S}=-3\pi Q^2/(4b^2)$. The Janis--Newman--Winicour solution of mass $M$ carries a scalar field that falls as $\sqrt{3/(16\pi G)}\,2Q/\rho$ when its parameter $\gamma\le1$ satisfies $1/\gamma^2=1+3Q^2/(GM)^2$~\cite{JanisNewmanWinicour1968,Virbhadra1998}, and the prediction for its second-order coefficient is therefore $(\pi/4)(16-1/\gamma^2)$. Ray integration in the exact metric at $b=2\times10^4\,GM$ gives $3.7507\pi$, $3.6920\pi$, $3.4904\pi$ and $3.0004\pi$ for $\gamma=1$, $0.9$, $0.7$ and $0.5$, against $3.7500\pi$, $3.6914\pi$, $3.4898\pi$ and $3.0000\pi$, the residual being the third-order term, which scales as $1/b$ from $b=2\times10^4$ and $4\times10^4 GM$ recovers the four predicted values to better than $10^{-6}$.

\section{Deflection on the Schwarzschild background}
\label{app:curved}

The correction sought is of order $10^{-8}$ of the leading deflection and smaller, and cannot be obtained as the difference of two independently computed angles. We use instead the fact that, for $\phi\ll1$, the cloud enters Eq.~(\ref{eq:exactE}) linearly through $M-m(r)$ and $\sigma(r)$. The decaying solution of Eq.~(\ref{eq:kg}) is obtained by integrating its logarithmic derivative inwards from a radius many scalaron ranges beyond $b$, a direction in which the growing solution is suppressed. Equations~(\ref{eq:backreaction}) are then integrated inwards with the field normalised to unity at $r_0$. The resulting profiles are multiplied by a common factor chosen so that they change the deflection by one part in $10^3$, Eq.~(\ref{eq:exactE}) is evaluated for two values of that factor and for none, and the linear response is extracted from the three angles, the two scaled results agreeing to better than $1\%$. The physical correction follows on multiplying by $\phi_0^{\,2}$. For the comparison at fixed charge, $\phi_0$ is taken from Eq.~(\ref{eq:phi}) at the isotropic radius $\rho_0$ related to $r_0$ by $r_0=\rho_0\left(1+GM/2\rho_0\right)^2$. For the delay, the travel-time difference at fixed $b$ is converted to the first variation of the Fermat potential by subtracting $b$ times the deflection difference.

\section{Derivation from the second-order Jordan-frame metric}
\label{app:jordan}

In the notation of Vanderveld, Caldwell and Rhodes~\cite{VanderveldCaldwellRhodes2011}, the static metric has $A=1-A_1-A_2$ and $C=1+B_1+B_2$ at $c=1$, where subscripts denote the order. Set $A_1=2u+\phi$, $B_1=2u-\phi$ and $\lambda^2R_1=3\phi$, where $R_1$ is the first-order Ricci scalar and the scalaron mass of that work is $1/\lambda$. In Eq.~(3.16) of that work the local contribution to $A_2+B_2$ is
\begin{equation}
-\tfrac12 u^2-4u\phi-\tfrac38\phi^2 .
\end{equation}
The optical index squared contains $A_2+B_2+A_1(A_1+B_1)$ at second order. The last term contributes $+4u\phi$ and cancels the mixed term. In the exterior, the remaining source term in Eq.~(3.15) of that work contributes $\lambda^2R_1^2/6$. Thus the scalar-dependent part $H$ of the optical index squared satisfies
\begin{align}
\nabla^2 H
&=-\tfrac38\nabla^2(\phi^2)+\frac{3\phi^2}{2\lambda^2}\notag\\
&=\tfrac34\left(\frac{\phi^2}{\lambda^2}-\phi'^2\right),
\label{eq:optical-laplacian}
\end{align}
where the prime denotes $d/d\rho$ and the last step uses the flat exterior scalar equation $\nabla^2\phi=\phi/\lambda^2$. Matching the asymptotic mass to the Schwarzschild reference fixes the harmonic monopole of the difference to zero.

At this order the scalar contribution to the index is $H/2$. The first-order bending formula, applied to this perturbation, and Gauss's law outside the cylinder of radius $b$ give
\begin{align}
\hat\alpha_{\rm S}(b)
&=\frac{1}{4\pi b}\int_{s>b}\nabla^2H\,d^3x \notag\\
&=\frac{3}{4b}\int_b^\infty \rho\sqrt{\rho^2-b^2}
  \left(\frac{\phi^2}{\lambda^2}-\phi'^2\right)d\rho .
\end{align}
The flux at infinity vanishes at fixed mass. Using the radial scalar equation gives
$(\phi'^2-\phi^2/\lambda^2)'=-4\phi'^2/\rho$.
Integration by parts now yields Eq.~(\ref{eq:aSgeneral}), since the factor $(\rho^2-b^2)^{3/2}$ vanishes at the lower endpoint and the screened field vanishes at infinity. Inserting the Yukawa solution gives Eq.~(\ref{eq:S}).

\section{Second-order exterior in the Einstein frame}
\label{app:einstein}

In isotropic coordinates the Einstein-frame metric is $d\tilde s^2=-\tilde A\,dt^2+\tilde C\,(d\rho^2+\rho^2d\Omega^2)$, with $\tilde A=1-2u+2u^2+\bar\alpha$ and $\tilde C=1+2u+\tfrac32u^2+\gamma$. To the order needed the field equations outside the source are
\begin{equation}
\tilde G_{\mu\nu}=\tfrac32\left[\partial_\mu\phi\,\partial_\nu\phi-\tfrac12\tilde g_{\mu\nu}\left((\partial\phi)^2+\lambda^{-2}\phi^2\right)\right] ,
\end{equation}
and the scalar self-interaction first matters at order $e^{-3\rho/\lambda}$. The residuals of $\tilde G_{\mu\nu}-\tilde T_{\mu\nu}$ are proportional to $e^{-2\rho/\lambda}$ alone. No source proportional to $e^{-\rho/\lambda}$ arises, because the scalar stress is quadratic and $\phi_1$ is the only scalar at this order, while the homogeneous solutions of the metric equations are massless. The corrections solve
\begin{align}
\gamma''+\frac{2}{\rho}\gamma' &= -\frac{3Q^2}{\lambda^2}\,\frac{2\rho^2+2\lambda\rho+\lambda^2}{\rho^4}\,e^{-2\rho/\lambda} , \notag\\
\left(\bar\alpha+\gamma\right)' &= \frac{3Q^2}{\lambda}\,\frac{\lambda+2\rho}{\rho^3}\,e^{-2\rho/\lambda} ,
\end{align}
with solutions that decay at infinity,
\begin{align}
\gamma &= -\frac{3Q^2}{2}\,\frac{e^{-2\rho/\lambda}}{\rho^2} , \notag\\
\bar\alpha+\gamma &= -\frac{3Q^2}{\lambda}\left[\frac{\lambda}{\rho^2}E_3\!\left(\frac{2\rho}{\lambda}\right)+\frac{2}{\rho}E_2\!\left(\frac{2\rho}{\lambda}\right)\right] ,
\end{align}
where $E_n$ is the exponential integral. A homogeneous term proportional to $1/\rho$ only renormalises $M$. The first-order scalar sources the metric at this order. Its own correction $\phi_2$ enters the stress-energy only at relative order $(GM/\lambda)\ln\rho$, that is, at third order in $GM$.

The $tt$ and $\rho\rho$ components of $\tilde G_{\mu\nu}-\tilde T_{\mu\nu}$ vanish for these solutions (symbolic check, including the $E_n$ form), and for a static spherically symmetric configuration the $\theta\theta$ equation follows from them and the scalar equation through the contracted Bianchi identity. On the first-order Newtonian background, in isotropic coordinates, the scalar equation reads $(\nabla^2-\lambda^{-2})\phi_2=2GM\lambda^{-2}\phi_1/\rho$ plus terms of order $e^{-2\rho/\lambda}$. Its solution contains $-(2Q\,GM/\lambda)\,e^{-\rho/\lambda}\ln\rho/\rho$, which is the Yukawa tail of a massive field on a Newtonian background, with the exponent shift $\rho^{-1-GM/\lambda}$. The Jordan-frame equations are equivalent to these through the exact map $g=\tilde g/F$, $\psi=\ln F$, and $\phi_2$ does not enter $n$ at second order, since $C/A$ is frame independent.

\bibliographystyle{apsrev4-2}
\bibliography{references-merged}

@article{KumaranLopes2026,
  author = {Kumaran, Yashmitha and Lopes, Il{\'i}dio},
  title = {Screened scalar hair and the weak-lensing separation of black holes from neutron stars in quadratic {$f(R)$} gravity},
  journal = {Eur. Phys. J. C},
  volume = {86},
  pages = {1267},
  year = {2026},
  doi = {10.1140/epjc/s10052-026-16565-4},
  eprint = {2609.04419},
  archivePrefix = {arXiv},
  primaryClass = {gr-qc}
}

@article{Starobinsky1980,
  author = {Starobinsky, A. A.},
  title = {A new type of isotropic cosmological models without singularity},
  journal = {Phys. Lett. B},
  volume = {91},
  pages = {99--102},
  year = {1980},
  doi = {10.1016/0370-2693(80)90670-X}
}

@article{Stelle1978,
  author = {Stelle, K. S.},
  title = {Classical gravity with higher derivatives},
  journal = {Gen. Relativ. Gravit.},
  volume = {9},
  pages = {353--371},
  year = {1978},
  doi = {10.1007/BF00760427}
}

@article{Whitt1984,
  author = {Whitt, Brian},
  title = {Fourth-order gravity as general relativity plus matter},
  journal = {Phys. Lett. B},
  volume = {145},
  pages = {176--178},
  year = {1984},
  doi = {10.1016/0370-2693(84)90332-0}
}

@article{SotiriouFaraoni2010,
  author = {Sotiriou, Thomas P. and Faraoni, Valerio},
  title = {{$f(R)$} theories of gravity},
  journal = {Rev. Mod. Phys.},
  volume = {82},
  pages = {451--497},
  year = {2010},
  doi = {10.1103/RevModPhys.82.451}
}

@article{DeFeliceTsujikawa2010,
  author = {De Felice, Antonio and Tsujikawa, Shinji},
  title = {{$f(R)$} theories},
  journal = {Living Rev. Relativ.},
  volume = {13},
  pages = {3},
  year = {2010},
  doi = {10.12942/lrr-2010-3}
}

@article{BerryGair2011,
  author = {Berry, Christopher P. L. and Gair, Jonathan R.},
  title = {Linearized {$f(R)$} gravity: {G}ravitational radiation and {S}olar {S}ystem tests},
  journal = {Phys. Rev. D},
  volume = {83},
  pages = {104022},
  year = {2011},
  doi = {10.1103/PhysRevD.83.104022}
}

@article{GibbonsWerner2008,
  author = {Gibbons, G. W. and Werner, M. C.},
  title = {Applications of the {G}auss--{B}onnet theorem to gravitational lensing},
  journal = {Class. Quantum Grav.},
  volume = {25},
  pages = {235009},
  year = {2008},
  doi = {10.1088/0264-9381/25/23/235009}
}

@article{Ishihara2016,
  author = {Ishihara, Asahi and Suzuki, Yusuke and Ono, Toshiaki and Kitamura, Takao and Asada, Hideki},
  title = {Gravitational bending angle of light for finite distance and the {G}auss--{B}onnet theorem},
  journal = {Phys. Rev. D},
  volume = {94},
  pages = {084015},
  year = {2016},
  doi = {10.1103/PhysRevD.94.084015}
}

@article{EpsteinShapiro1980,
  author = {Epstein, Reuben and Shapiro, Irwin I.},
  title = {Post-post-{N}ewtonian deflection of light by the {S}un},
  journal = {Phys. Rev. D},
  volume = {22},
  pages = {2947--2949},
  year = {1980},
  doi = {10.1103/PhysRevD.22.2947}
}

@article{FischbachFreeman1980,
  author = {Fischbach, Ephraim and Freeman, Belvin S.},
  title = {Second-order contribution to the gravitational deflection of light},
  journal = {Phys. Rev. D},
  volume = {22},
  pages = {2950--2952},
  year = {1980},
  doi = {10.1103/PhysRevD.22.2950}
}

@article{KeetonPetters2005,
  author = {Keeton, Charles R. and Petters, A. O.},
  title = {Formalism for testing theories of gravity using lensing by compact objects: {S}tatic, spherically symmetric case},
  journal = {Phys. Rev. D},
  volume = {72},
  pages = {104006},
  year = {2005},
  doi = {10.1103/PhysRevD.72.104006}
}

@article{Dicke1962,
  author = {Dicke, R. H.},
  title = {{M}ach's principle and invariance under transformation of units},
  journal = {Phys. Rev.},
  volume = {125},
  pages = {2163--2167},
  year = {1962},
  doi = {10.1103/PhysRev.125.2163}
}

@article{FaraoniNadeau2007,
  author = {Faraoni, Valerio and Nadeau, Shahn},
  title = {(Pseudo)issue of the conformal frame revisited},
  journal = {Phys. Rev. D},
  volume = {75},
  pages = {023501},
  year = {2007},
  doi = {10.1103/PhysRevD.75.023501}
}

@article{Lubini2011,
  author = {Lubini, M. and Tortora, C. and N{\"a}f, J. and Jetzer, Ph. and Capozziello, S.},
  title = {Probing the dark matter issue in {$f(R)$}-gravity via gravitational lensing},
  journal = {Eur. Phys. J. C},
  volume = {71},
  pages = {1834},
  year = {2011},
  doi = {10.1140/epjc/s10052-011-1834-8}
}

@article{StabileStabile2012,
  author = {Stabile, A. and Stabile, An.},
  title = {Weak gravitational lensing in fourth order gravity},
  journal = {Phys. Rev. D},
  volume = {85},
  pages = {044014},
  year = {2012},
  doi = {10.1103/PhysRevD.85.044014}
}

@article{GiacchiniShapiro2018,
  author = {Giacchini, Breno L. and Shapiro, Ilya L.},
  title = {Light bending in {$F[g(\square)R]$} extended gravity theories},
  journal = {Phys. Lett. B},
  volume = {780},
  pages = {54--60},
  year = {2018},
  doi = {10.1016/j.physletb.2018.02.055}
}

@article{BuoninfanteGiacchini2020,
  author = {Buoninfante, Luca and Giacchini, Breno L.},
  title = {Light bending by a slowly rotating source in quadratic theories of gravity},
  journal = {Phys. Rev. D},
  volume = {102},
  pages = {024020},
  year = {2020},
  doi = {10.1103/PhysRevD.102.024020}
}

@article{CrisnejoGallo2018,
  author = {Crisnejo, Gabriel and Gallo, Emanuel},
  title = {Weak lensing in a plasma medium and gravitational deflection of massive particles using the {G}auss--{B}onnet theorem. {A} unified treatment},
  journal = {Phys. Rev. D},
  volume = {97},
  pages = {124016},
  year = {2018},
  doi = {10.1103/PhysRevD.97.124016}
}

@article{Sbisa2019,
  author = {Sbis{\`a}, Fulvio and Piattella, Oliver F. and Jor{\'a}s, Sergio E.},
  title = {Pressure effects in the weak-field limit of {$f(R)=R+\alpha R^{2}$} gravity},
  journal = {Phys. Rev. D},
  volume = {99},
  pages = {104046},
  year = {2019},
  doi = {10.1103/PhysRevD.99.104046}
}

@article{SotiriouFaraoni2012,
  author = {Sotiriou, Thomas P. and Faraoni, Valerio},
  title = {Black holes in scalar-tensor gravity},
  journal = {Phys. Rev. Lett.},
  volume = {108},
  pages = {081103},
  year = {2012},
  doi = {10.1103/PhysRevLett.108.081103}
}

@article{KumaranLopes2026b,
  author = {Kumaran, Yashmitha and Lopes, Il{\'i}dio},
  title = {Weak gravitational lensing by a dark-matter--admixed neutron star: {A} self-consistent two-fluid halo and the {G}auss--{B}onnet deflection angle},
  journal = {Phys. Rev. D},
  volume = {114},
  pages = {063033},
  year = {2026},
  doi = {10.1103/kn9r-1ymy}
}

@article{PanotopoulosLopes2018,
  author = {Panotopoulos, Grigoris and Lopes, Il{\'i}dio},
  title = {Dark stars in {S}tarobinsky's model},
  journal = {Phys. Rev. D},
  volume = {97},
  pages = {024025},
  year = {2018},
  doi = {10.1103/PhysRevD.97.024025}
}

@article{LopesPanotopoulos2018,
  author = {Lopes, Il{\'i}dio and Panotopoulos, Grigoris},
  title = {Dark matter admixed strange quark stars in the {S}tarobinsky model},
  journal = {Phys. Rev. D},
  volume = {97},
  pages = {024030},
  year = {2018},
  doi = {10.1103/PhysRevD.97.024030}
}

@article{FaberVisser2006,
  author = {Faber, T. and Visser, M.},
  title = {Combining rotation curves and gravitational lensing: how to measure the equation of state of dark matter in the galactic halo},
  journal = {Mon. Not. R. Astron. Soc.},
  volume = {372},
  pages = {136--142},
  year = {2006},
  doi = {10.1111/j.1365-2966.2006.10845.x}
}

@article{BrunetonEspositoFarese2007,
  author = {Bruneton, Jean-Philippe and Esposito-Far{\`e}se, Gilles},
  title = {Field-theoretical formulations of {MOND}-like gravity},
  journal = {Phys. Rev. D},
  volume = {76},
  pages = {124012},
  year = {2007},
  doi = {10.1103/PhysRevD.76.124012}
}

@article{JanisNewmanWinicour1968,
  author = {Janis, Allen I. and Newman, Ezra T. and Winicour, Jeffrey},
  title = {Reality of the {S}chwarzschild singularity},
  journal = {Phys. Rev. Lett.},
  volume = {20},
  pages = {878--880},
  year = {1968},
  doi = {10.1103/PhysRevLett.20.878}
}

@article{Virbhadra1998,
  author = {Virbhadra, K. S. and Narasimha, D. and Chitre, S. M.},
  title = {Role of the scalar field in gravitational lensing},
  journal = {Astron. Astrophys.},
  volume = {337},
  pages = {1--8},
  year = {1998},
  eprint = {astro-ph/9801174},
  archivePrefix = {arXiv}
}

@article{GalloMoreschi2011,
  author = {Gallo, Emanuel and Moreschi, Osvaldo M.},
  title = {Gravitational lens optical scalars in terms of energy-momentum distributions},
  journal = {Phys. Rev. D},
  volume = {83},
  pages = {083007},
  year = {2011},
  doi = {10.1103/PhysRevD.83.083007}
}

@article{KhouryWeltman2004,
  author = {Khoury, Justin and Weltman, Amanda},
  title = {Chameleon cosmology},
  journal = {Phys. Rev. D},
  volume = {69},
  pages = {044026},
  year = {2004},
  doi = {10.1103/PhysRevD.69.044026}
}

@article{VanderveldCaldwellRhodes2011,
  author = {Vanderveld, R. Ali and Caldwell, Robert R. and Rhodes, Jason},
  title = {Second-order weak lensing from modified gravity},
  journal = {Phys. Rev. D},
  volume = {84},
  pages = {123510},
  year = {2011},
  doi = {10.1103/PhysRevD.84.123510}
}

@article{Sotani2017,
  author = {Sotani, Hajime},
  title = {Pulse profiles from a pulsar in scalar-tensor gravity},
  journal = {Phys. Rev. D},
  volume = {96},
  pages = {104010},
  year = {2017},
  doi = {10.1103/PhysRevD.96.104010}
}

@article{LeeEtAl2020,
  author = {Lee, J. G. and Adelberger, E. G. and Cook, T. S. and Fleischer, S. M. and Heckel, B. R.},
  title = {New Test of the Gravitational {$1/r^2$} Law at Separations down to {$52\,\mu\mathrm{m}$}},
  journal = {Phys. Rev. Lett.},
  volume = {124},
  pages = {101101},
  year = {2020},
  doi = {10.1103/PhysRevLett.124.101101}
}

@misc{KumaranLopesScalarCharge2026,
  author = {Kumaran, Yashmitha and Lopes, Il{\'i}dio},
  title = {Scalar charge of neutron stars and accreting black holes in {Starobinsky} gravity: quasi-universal relations, the trace anomaly and gravitational-wave sensitivity},
  year = {2026},
  eprint = {2611.19510v1},
  archivePrefix = {arXiv},
  doi = {10.48550/arXiv.2611.19510}
}

@article{HuEtAl2022,
  author = {Hu, H. and Kramer, M. and Champion, D. J. and Wex, N. and others},
  title = {Gravitational signal propagation in the double pulsar studied with the {MeerKAT} telescope},
  journal = {Astron. Astrophys.},
  volume = {667},
  pages = {A149},
  year = {2022},
  doi = {10.1051/0004-6361/202244825}
}

@article{FreireWex2024,
  author = {Freire, Paulo C. C. and Wex, Norbert},
  title = {Gravity experiments with radio pulsars},
  journal = {Living Rev. Relativ.},
  volume = {27},
  pages = {5},
  year = {2024},
  doi = {10.1007/s41114-024-00051-y}
}

@misc{GuptaSagunski2026,
  author = {Gupta, Pawan Kumar and Sagunski, Laura},
  title = {Gravitational-wave constraints on {$R^2$} gravity},
  year = {2026},
  eprint = {2611.06902},
  archivePrefix = {arXiv},
  doi = {10.48550/arXiv.2611.06902}
}

@article{BachsEstebanLopesRubio2025,
  author = {Bachs-Esteban, Joan and Lopes, Il{\'i}dio and Rubio, Javier},
  title = {Structural implications of the chameleon mechanism on white dwarfs},
  journal = {Universe},
  volume = {11},
  pages = {237},
  year = {2025},
  doi = {10.3390/universe11070237}
}

@article{Blandford:1986zz,
    author = "Blandford, Roger and Narayan, Ramesh",
    title = "{Fermat's principle, caustics, and the classification of gravitational lens images}",
    doi = "10.1086/164709",
    journal = "Astrophys. J.",
    volume = "310",
    pages = "568--582",
    year = "1986"
}

@article{Virbhadra:1999nm,
    author = "Virbhadra, K. S. and Ellis, George F. R.",
    title = "{Schwarzschild black hole lensing}",
    eprint = "astro-ph/9904193",
    archivePrefix = "arXiv",
    doi = "10.1103/PhysRevD.62.084003",
    journal = "Phys. Rev. D",
    volume = "62",
    pages = "084003",
    year = "2000"
}

@article{Claudel:2000yi,
    author = "Claudel, Clarissa-Marie and Virbhadra, K. S. and Ellis, G. F. R.",
    title = "{The Geometry of photon surfaces}",
    eprint = "gr-qc/0005050",
    archivePrefix = "arXiv",
    doi = "10.1063/1.1308507",
    journal = "J. Math. Phys.",
    volume = "42",
    pages = "818--838",
    year = "2001"
}

@article{Perlick:2021aok,
    author = "Perlick, Volker and Tsupko, Oleg Yu.",
    title = "{Calculating black hole shadows: Review of analytical studies}",
    eprint = "2105.07101",
    archivePrefix = "arXiv",
    primaryClass = "gr-qc",
    doi = "10.1016/j.physrep.2021.10.004",
    journal = "Phys. Rept.",
    volume = "947",
    pages = "1--39",
    year = "2022"
}

@article{Virbhadra:2002ju,
    author = "Virbhadra, K. S. and Ellis, G. F. R.",
    title = "{Gravitational lensing by naked singularities}",
    doi = "10.1103/PhysRevD.65.103004",
    journal = "Phys. Rev. D",
    volume = "65",
    pages = "103004",
    year = "2002"
}

\end{document}